\documentclass[aps,prd,onecolumn,notitlepage,superscriptaddress,nofootinbib,longbibliography]{revtex4-2}
\usepackage{graphicx}
\usepackage{amsmath}
\usepackage{amsfonts}
\usepackage{amssymb}
\usepackage{xcolor}
\usepackage[normalem]{ulem}
\usepackage{CJK}
\usepackage{subfigure}
\usepackage{amsthm}
\usepackage{mathrsfs}
\usepackage{url}
\usepackage{array}
\usepackage{dcolumn}
\usepackage{appendix}
\usepackage[hidelinks]{hyperref}
\begin{document}
\title{Periodic orbits and their gravitational waveforms in a Kerr--MOG black hole}

\newcommand{\HunanAff}{Department of Physics, Institute of Interdisciplinary
	Studies, Key Laboratory of Low Dimensional Quantum Structures and Quantum
	Control of Ministry of Education, Synergetic Innovation Center for Quantum
	Effects and Applications, and Hunan Research Center of the Basic Discipline
	for Quantum Effects and Quantum Technologies, Hunan Normal University,
	Changsha 410081, China}

\newcommand{\YangzhouAff}{Center for Gravitation and Cosmology, College of
	Physical Science and Technology, Yangzhou University, Yangzhou 225009, China}

\author{Deshui~Cao}
\affiliation{\HunanAff}

\author{Huajie~Gong}
\affiliation{\HunanAff}

\author{Zhong-Wu~Xia}
\email{zwxia@hunnu.edu.cn}
\affiliation{\HunanAff}

\author{Qiyuan~Pan}
\email{panqiyuan@hunnu.edu.cn}
\affiliation{\HunanAff}
\affiliation{\YangzhouAff}

\author{Jiliang~Jing}
\email{jljing@hunnu.edu.cn}
\affiliation{\HunanAff}
\affiliation{\YangzhouAff}

\begin{abstract}
	We investigate the prograde and retrograde periodic orbits around a rotating black hole in the modified gravity (MOG) and present the corresponding gravitational waveforms. From the timelike geodesic equations, we obtain the allowed regions for prograde and retrograde bound motions in this Kerr--MOG spacetime. We observe that the orbital eccentricity increases as the rational number classifying periodic orbits or the MOG parameter increases for both prograde and retrograde periodic orbits, while the eccentricity increases as the black hole spin increases for prograde orbits but decreases for retrograde orbits. The nearby prograde aperiodic orbits exhibit counterclockwise precession but their retrograde counterparts exhibit clockwise precession, which serves as a good probe of prograde and retrograde orbits. Moreover, we obtain the gravitational waveforms and find that the differences in the peak amplitude and phase between the prograde and retrograde waveforms depend on the MOG parameter and black hole spin. Performing discrete Fourier transforms of the time-domain waveforms, we note that the dominant spectral lines lie in the millihertz range and parts of the characteristic strain curves for both prograde and retrograde periodic orbits can fall within the sensitivity ranges of LISA, Taiji and TianQin, suggesting that these Kerr--MOG signals may be detectable by future space-based gravitational wave detectors.

\end{abstract}

\maketitle

\section{Introduction}\label{sec:intro}
Since the first detection of gravitational waves (GWs) from a binary black hole merger, GW astronomy has opened a new window for testing general relativity (GR) and modified gravity in the strong-field regime \cite{LIGOScientific:2016aoc,LIGOScientific:2016vpg,LIGOScientific:2016TestsGR}. Among the various GW sources, extreme-mass-ratio inspirals (EMRIs) are among the primary targets of future space-based detectors \cite{Gong:2021gvw} such as the Laser Interferometer Space Antenna (LISA) \cite{LISA:2017pwj}, Taiji \cite{Hu:2017mde} and TianQin \cite{TianQin:2015yph}. In an EMRI system, a stellar-mass compact object moves around a supermassive black hole and gradually spirals into it \cite{Hughes:2000pf}. Owing to the extreme mass ratio, the smaller object can be treated as a test body moving in the background spacetime of the primary. Before the final plunge, it completes about $ 10^4\text{--}10^5$ orbital cycles in the strong-field region \cite{Berry:2019EMRI}. Consequently, the emitted waveforms carry rich information about the spacetime geometry of the central object and provide a promising way to test the Kerr geometry predicted by GR and search for deviations that could arise in the modified gravity \cite{Babak:2017tow,Berti:2015itd,Zhang:2026lrd}.

The GWs emitted from an EMRI system are determined by the orbital motion of the small object around the central black hole \cite{Drasco:2006,Jing:2026lma}. Among the bound trajectories around a black hole, periodic orbits are a special class and play an important role in understanding the complicated motion and gravitational radiation from EMRIs. Since the orbital parameters of an EMRI evolve on a timescale much longer than the orbital period, the motion of the small object can be approximated by a bound geodesic. Levin and Perez-Giz introduced a taxonomy of periodic orbits for massive particles in which each orbit is characterized by the rational number $q=w+v/z$, where $z$, $w$ and $v$ are the zoom, whirl and vertex numbers, respectively \cite{Levin:2008mq,Levin:2009sk}. A particle on such a closed equatorial orbit executes zero or more quasi-circular revolutions near the periastron before zooming out toward the apastron \cite{Glampedakis:2002ya}. Since the rational numbers are dense in the real numbers, a generic aperiodic orbit can be approximated closely by a nearby periodic orbit \cite{Levin:2008mq,Levin:2008yp,Levin:2009sk}. Researchers have used the taxonomy of periodic orbits to study how the bound geodesic motion depends on the spacetime geometry. Such studies have been carried out for charged black holes and naked singularities \cite{Misra:2010pu,Babar:2017gsg}, for black holes in modified and quantum-corrected gravity \cite{Wei:2019zdf,Deng:2020yfm,Tu:2023xab,Yang:2024lmj,Li:2024tld,Junior:2024tmi,Lu:2025cxx}, for hairy and regular black holes \cite{Lin:2023rmo,Meng:2024cnq,Zhao:2024exh,Gong:2025mne}, and for black holes surrounded by quintessence or a dark matter halo \cite{Wang:2022tfo,Ahmed:2025azu,Haroon:2025rzx}. Comparing the resulting orbits with their Schwarzschild or Kerr counterparts can reveal orbital signatures that distinguish between different black hole geometries. The gravitational radiation emitted along a periodic orbit reflects the motion of the small object, with the zoom and whirl stages leaving distinct features in the waveform. This connection makes gravitational waves from periodic orbits a promising probe of the spacetime geometry around black holes. Several of the studies cited above have also investigated the corresponding gravitational waveforms \cite{Tu:2023xab,Yang:2024lmj,Haroon:2025rzx,Meng:2024cnq,Zhao:2024exh,Gong:2025mne,Ahmed:2025azu}. Although many of the examples above involve static, spherically symmetric spacetimes, periodic orbits have also been studied in rotating backgrounds such as Kerr--Sen and renormalization-group-improved Kerr black holes \cite{Liu:2018vea,Li:2025sfe}. Such studies are relatively few, even though spin breaks the degeneracy between prograde and retrograde orbits that may respond differently to a deviation from the Kerr geometry.

Moffat’s scalar-tensor-vector gravity (STVG), also known as the modified gravity (MOG), introduces scalar fields and a massive vector field in addition to the metric tensor. In this theory, the scalar fields enhance the gravitational attraction, while the vector field produces a repulsive gravitational force \cite{Moffat:2005si}. The theory has been used to explain the rotation curves of galaxies \cite{MoffatRahvar2013,DavariRahvar2020,MoffatToth2024}, as well as to study gravitational lensing by clusters \cite{MoffatToth2009,IsraelMoffat2018}. The STVG admits a rotating Kerr--MOG black hole solution, in which the dimensionless parameter $\alpha$ measures the deviation from the Kerr geometry \cite{Moffat:2014aja}. The studies of Kerr--MOG black holes have examined the superradiance and stationary scalar clouds \cite{Wondrak:2018fza,Qiao:2020fta}, black hole mergers \cite{Wei:2018aft}, black hole shadows \cite{Moffat:2015kva,Guo:2018kis}, and strong gravitational lensing \cite{Kuang:2022ojj}. Turning to gravitational waves, Qiao \textit{et al.} computed numerical kludge EMRI waveforms in the Kerr--MOG spacetime with the radiation reaction and showed that the MOG parameter shifts the fundamental orbital frequencies and leaves imprints on the resulting waveforms \cite{Qiao:2024gfb}. Periodic orbits and their GW radiation have been studied in the Schwarzschild--MOG spacetime \cite{Shabbir:2025kqh}. Without spin, prograde and retrograde orbits are mirror images, and the interplay between spin and $\alpha$ cannot arise. The periodic orbits of the rotating Kerr--MOG black hole and their gravitational waveforms have not yet been investigated. For a rotating Kerr--MOG black hole, it is natural to ask how prograde and retrograde periodic orbits of the same class differ and how these differences are reflected in their gravitational waveforms. To answer these questions, we consider the Kerr--MOG spacetime, compare the prograde and retrograde equatorial periodic orbits and calculate the resulting waveforms with the numerical kludge method \cite{Babak:2006uv}. We also investigate how the black hole spin and the MOG parameter affect the prograde and retrograde branches and their waveforms. The study will help us understand the zoom-whirl structure of prograde and retrograde periodic orbits, whose imprints are inherited by the gravitational waveforms and are therefore potentially detectable by future space-based GW observatories, offering a promising method to probe the Kerr--MOG spacetime.

Our work is organized as follows. In Sec.~\ref{sec:BHgeodesics}, we introduce the Kerr--MOG spacetime and obtain the timelike geodesic equations, together with the conditions for the marginally bound orbit and the innermost stable circular orbit. In Sec.~\ref{sec:periodicorbits}, we present the classification of periodic orbits for the prograde and retrograde trajectories. In Sec.~\ref{sec:NKwaveforms}, we study the gravitational waveforms of the periodic orbits around the Kerr--MOG black hole and analyze their behavior in the time and frequency domains. Finally, we summarize the main results in Sec.~\ref{sec:conclusion}.

\section{Black hole and geodesics}\label{sec:BHgeodesics}
In this section, we introduce the stationary, axisymmetric Kerr--MOG black hole of STVG and examine the geodesic motion of massive particles around it. We begin with the line element in Boyer--Lindquist coordinates \cite{Moffat:2015kva}
\begin{equation}\label{metric}
	ds^2=-\frac{\Delta}{\rho^2 }(dt-a\sin ^2\theta d\phi )^2+\frac{\rho^2}{\Delta} dr^2+\rho^2d\theta^2+\frac{\sin ^2\theta}{\rho^2}\left [ a dt - (r^2+a^2)d\phi \right ]^2,
\end{equation}
with the metric functions given by
\begin{equation}
	\rho^2\equiv r^2+a^2\cos ^2\theta, ~~~~	\Delta \equiv r^2-2G_NMr+a^2+\frac{\alpha}{(1+\alpha)} G_N^2M^2,
\end{equation}
where $M$ is the Arnowitt--Deser--Misner (ADM) mass, $a$ is the spin parameter, and $G_N$ is Newton's gravitational constant. The dimensionless parameter $\alpha$ measures the deviation of MOG from GR through the relation $G=(1+\alpha)G_N$, which describes the modification of the gravitational coupling relative to Newton's constant \cite{Moffat:2014aja,Moffat:2015kva}. For $\alpha>0$, the gravitational coupling is enhanced, whereas the Kerr solution is recovered for $\alpha=0$. We set $G_N=c=1$ hereafter for convenience. The horizon radii are obtained by solving $\Delta=0$
\begin{equation}
	r_\pm=M\pm\sqrt{\frac{M^2}{1+\alpha}-a^2}.
\end{equation}
For $a\neq 0$, the MOG parameter $\alpha$ is restricted to the range \cite{Sheoran:2017dwb}
\begin{equation}
	0\leq\alpha\leq\frac{M^2}{a^2}-1,
\end{equation}
where the lower and upper bounds correspond to the Kerr and extremal Kerr--MOG black holes, respectively.

We consider the geodesic motion of a test particle with the mass $\mu=1$ around the Kerr--MOG black hole. The equations of motion obtained from the Hamilton--Jacobi equation can be written as
\begin{align}
	&\rho^2  \dot{t}=a \left(L - aE\sin^2{\theta}\right) + \frac{r^2+a^2}{\Delta} \left[ E(r^2+a^2) - aL \right], \label{dtdtau}\\	
	&\rho^2 \dot{\phi}=\frac{L}{\sin^2{\theta}} - aE + \frac{a}{\Delta}\left[  E(r^2+a^2) -aL \right], \\
	&\rho^2 \dot{r}=\pm\sqrt{R(r)},	\label{drdtau}\\
	&\rho^2  \dot{\theta}=\pm\sqrt{\Theta(\theta)}, \label{dthetadtau}
\end{align}
where dots denote derivatives with respect to the proper time $\tau$. The radial and polar functions are defined as
\begin{align}
	&R(r)=\left[ E(r^2 + a^2) - aL \right]^2 - \Delta\left[r^2 + (L-aE)^2 + Q\right],\\
	&\Theta(\theta)=Q -\left[  a^2(1-E^2) + \frac{L^2}{\sin^2{\theta}} \right]\cos^2{\theta}.
\end{align}
Here, $E$ and $L$ are the conserved energy and azimuthal angular momentum per unit rest mass, with $Q$ denoting the Carter constant arising from the separability of the Hamilton--Jacobi equation. In this work, we restrict our attention to the equatorial motion with $\theta=\pi/2$, i.e., $Q=0$.

\begin{figure}[htbp]
	\centering
	\subfigure[Prograde]{\includegraphics[width=0.4\textwidth]{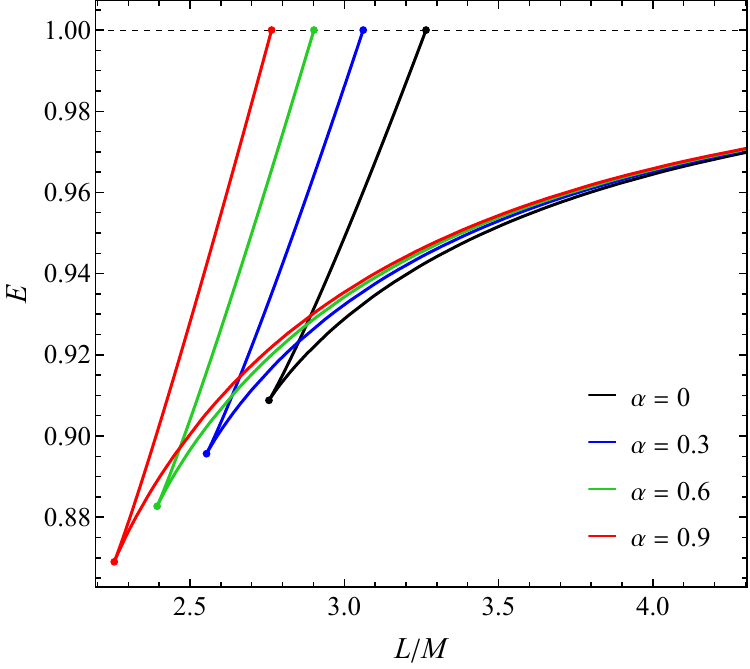}}
	\subfigure[Retrograde]{\includegraphics[width=0.4\textwidth]{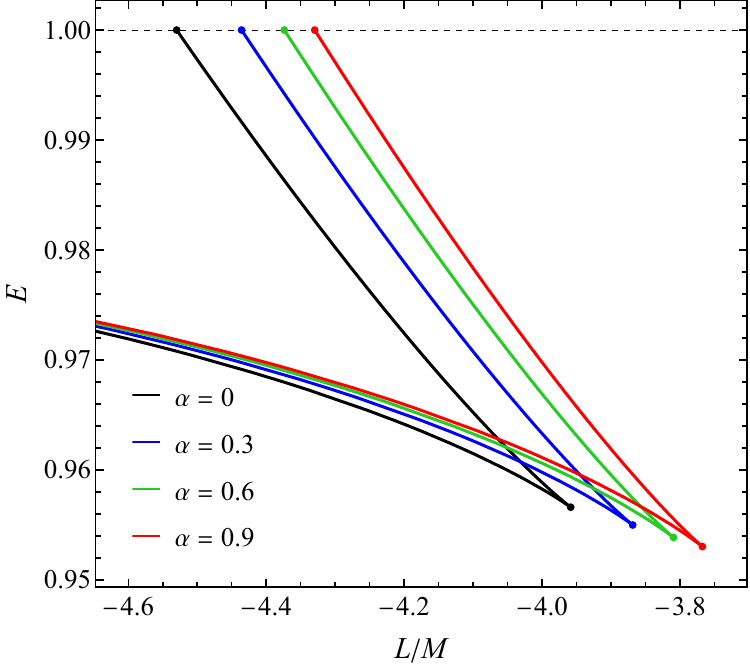}}
	\caption{The $(L/M,E)$ parameter space of circular orbits around a Kerr--MOG black hole for $a/M=0.6$ with different $\alpha$. The stable (lower) and unstable (upper) branches of each curve and the line $E=1$ define the region of bound motion.}
	\label{EL}
\end{figure}

Periodic orbits belong to the class of bound orbits, whose radial motion oscillates between the periastron and the apastron. A periodic orbit additionally returns to its initial state after a finite time. Understanding the allowed ranges of energy and angular momentum for the bound motion is therefore essential for the study of periodic orbits. We pay particular attention to two circular orbits, the marginally bound orbit (MBO) and the innermost stable circular orbit (ISCO). A particle on the MBO has the energy $E=1$, just enough to escape to infinity, while the ISCO is the orbit
with the smallest radius at which stable circular motion is possible. These two limiting orbits provide important reference points for locating the allowed region of bound motion. For circular orbits, we have
\begin{equation}
	R(r) = 0, \qquad \frac{dR(r)}{dr} = 0 .
\end{equation}
By solving these equations, we obtain the orbital energy and angular momentum
\begin{equation}\label{E}
	E= \frac{r^{2} - 2Mr + \chi \pm a\sqrt{Mr - \chi}}%
	{r\,\sqrt{\,r^{2} - 3Mr + 2\chi \pm 2a\sqrt{Mr - \chi}\,}} ,
\end{equation}
\begin{equation}\label{L}
	L = \pm\,\frac{\sqrt{Mr - \chi}\,
		\bigl(r^{2} + a^{2} \mp 2a\sqrt{Mr - \chi}\bigr)
		\mp a\chi}%
	{r \sqrt{\,r^{2} - 3Mr + 2\chi \pm 2a\sqrt{Mr - \chi}\,}} ,
\end{equation}
where $\chi=\alpha M^{2}/(1+\alpha)$. For $a>0$, equatorial orbits around a rotating black hole are defined as prograde or retrograde according to the sign of $L$, which is positive for the co-rotating orbit and negative for the counter-rotating orbit. It should be noted that the upper and lower signs in Eqs.~\eqref{E} and~\eqref{L} give the prograde and retrograde branches with $L>0$ and $L<0$. The energy of circular orbits approaches unity as $r\to\infty$, so the bound orbits have $E<1$. At the marginally bound limit $E=1$, the MBO satisfies
\begin{align}
	R(r)=0,~~~\frac{dR(r)}{dr}=0,~~~E=1. 
\end{align}
The ISCO is the boundary between stable and unstable circular orbits, which obeys
\begin{align}
	R(r)=0,~~~\frac{dR(r)}{dr}=0,~~~\frac{d^2R(r)}{dr^2}=0.
\end{align}
With the energy and angular momentum of prograde and retrograde circular orbits given by Eqs.~\eqref{E} and~\eqref{L}, we show the regions of the $(L/M,E)$ plane in Fig.~\ref{EL} that admit the bound motion for prograde and retrograde orbits, where the lower and upper branches of each curve correspond to stable and unstable circular orbits. The allowed region is bounded by these two branches and the line $E=1$. The two branches meet at the ISCO, and the unstable branch meets this line at the MBO. It is found that a larger deviation from general relativity (Kerr black hole with $\alpha=0$) arises as $\alpha$ increases, which means that the MOG parameter $\alpha$ has an important impact on the region of bound motion. Accordingly, we restrict $E$ and $L$ to the corresponding bound region for each $\alpha$ in the following study of periodic orbits.

\section{Periodic orbits}\label{sec:periodicorbits}
Periodic orbits are a class of bound orbits that return precisely to their initial conditions within a finite time, which requires the ratio between the radial and azimuthal frequencies to be rational. Following the taxonomy of Levin and Perez-Giz \cite{Levin:2008mq}, we label every periodic orbit by a triplet of integers $(z,w,v)$, where $z$, $w$ and $v$ denote the zoom, whirl and vertex numbers. The rational number $q$ connects this classification to the ratio of the azimuthal and radial frequencies. The rational value of $q$ corresponds to the periodic orbit, whereas the irrational value corresponds to the orbit that never closes. Any irrational number can be approximated by a nearby rational number, which is why nearby periodic orbits can approximate generic bound orbits. The study of periodic orbits therefore provides insight into the dynamics of generic bound orbits and their associated gravitational radiation.

\begin{figure}[htbp]
	\centering
	\subfigure[Prograde]{\includegraphics[width=0.4\textwidth]{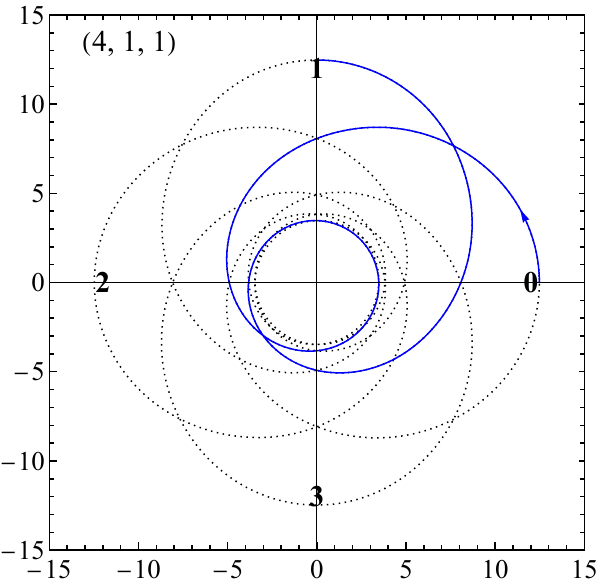}}
	\subfigure[Retrograde]{\includegraphics[width=0.4\textwidth]{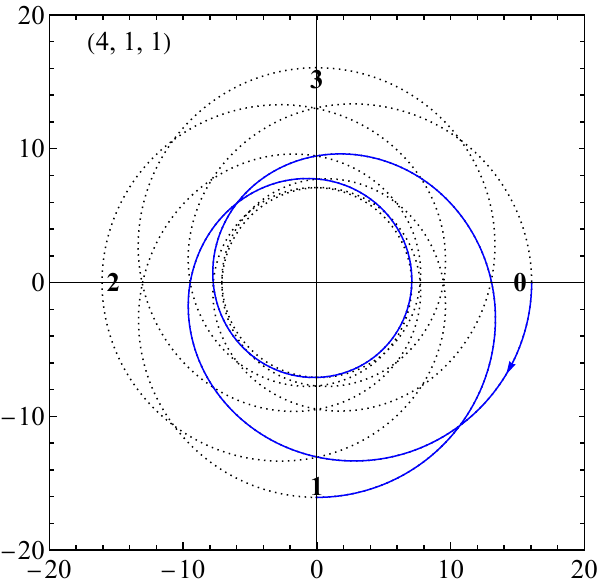}}
	\caption{The four-leafed orbits with $(z,w,v)=(4,1,1)$, $\alpha=0$ and $a/M=0.6$. The prograde (left) and retrograde (right) orbits have $(L/M,E)=(3,0.9442751)$ and $(-4.1,0.9644489)$, respectively.}
	\label{eg411}
\end{figure}

In this classification, the integer $z$ gives the number of leaves of a complete periodic orbit, while $w$ counts the additional revolutions around the black hole that the particle completes before it zooms out to apastron again. The apastra are numbered in azimuthal order, counterclockwise for the prograde motion and clockwise for the retrograde motion, with the initial apastron labeled 0. The integer $v$ labels the next apastron reached after one radial cycle starting from the initial apastron \cite{Levin:2008mq}. The integers $z$ and $v$ are required to be relatively prime in order to avoid the orbital degeneracy. For prograde orbits, the rational number $q$ can be written as
\begin{align}\label{DefineQ}
	q\equiv w + \frac{v}{z}=\frac{\omega_\phi}{\omega_r}-1 =\frac{\Delta\phi}{2\pi}-1,
\end{align}
where $\omega_r=2\pi/T_r$ and $\omega_\phi=\Delta\phi/T_r$ are the radial and azimuthal frequencies. The radial period $T_r$ is the coordinate time required for one complete radial cycle, during which the azimuthal angle changes by $\Delta\phi$. The integral over one complete radial cycle, from the periastron to the apastron and back, gives
\begin{align}\label{phi}
	\Delta\phi=\oint d\phi=2\int_{r_p}^{r_a}\frac{\dot{\phi}}{\dot{r}} dr=2\int_{r_p}^{r_a} \frac{( L- aE ) + \left[  E(r^2+a^2) -aL \right] a / \Delta}{\sqrt{\left[ E(r^2 + a^2) - aL  \right]^2 - \Delta\left[r^2 + (L-aE)^2 \right]}} dr.
\end{align}
Here, $r_a$ and $r_p$ are the radial turning points corresponding to the apastron and periastron radii. For the orbits considered here, Eq.~\eqref{phi} gives $\Delta\phi>0$ for the prograde motion and $\Delta\phi<0$ for the retrograde motion. To apply the same classification to both cases, we use $q=|\Delta\phi|/(2\pi)-1$, which reduces to Eq.~\eqref{DefineQ} for prograde orbits. We assign the vertex numbers for the prograde and retrograde $(4,1,1)$ orbits around a Kerr black hole as shown in Fig.~\ref{eg411}. In both cases, the particle starts at the apastron 0 and reaches the apastron 1 after one radial period. The apastron labels increase counterclockwise for the prograde orbit and clockwise for the retrograde orbit.

\begin{figure}[htbp]
	\centering
	\subfigure[Prograde, $a/M=0.6$]{\includegraphics[width=0.45\textwidth]{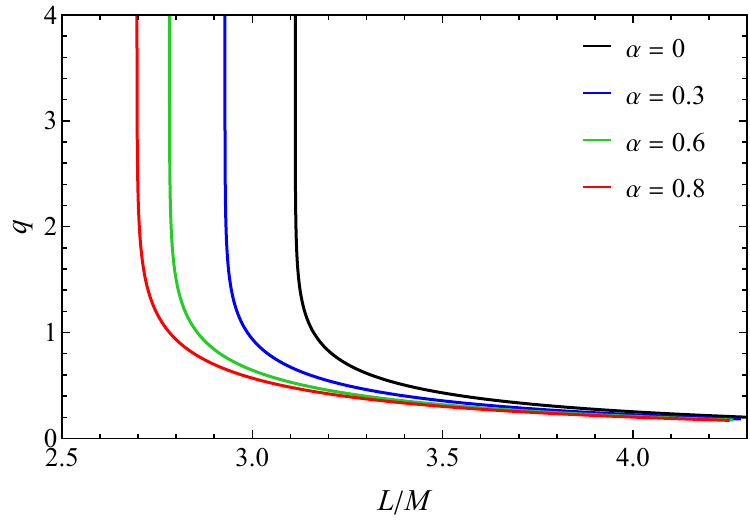}\label{qL-a}} 
	\subfigure[Prograde, $\alpha=0.3$]{\includegraphics[width=0.45\textwidth]{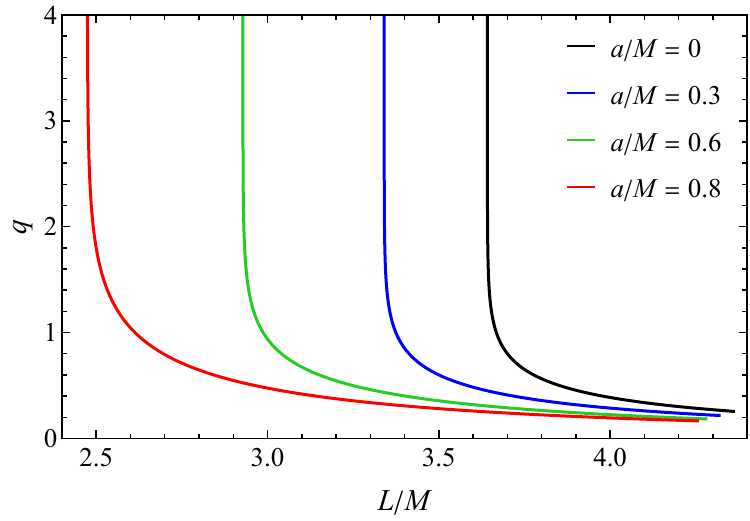}\label{qL-b}}
	\subfigure[Retrograde, $a/M=0.6$]{\includegraphics[width=0.45\textwidth]{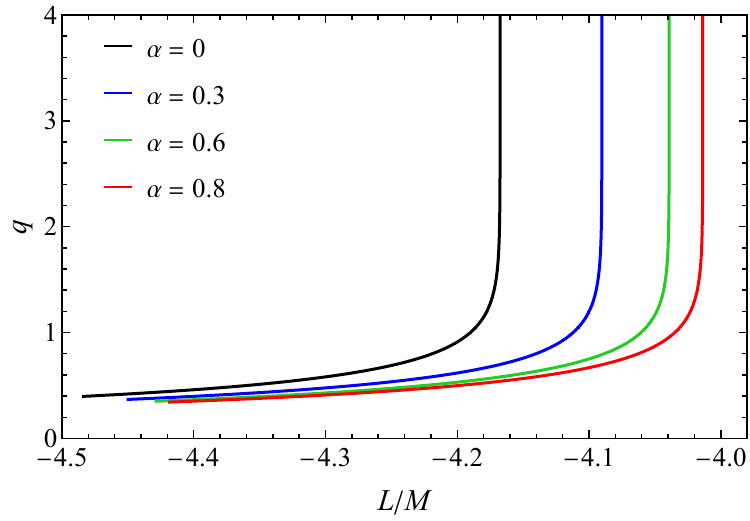}\label{qL-c}}
	\subfigure[Retrograde, $\alpha=0.3$]{\includegraphics[width=0.45\textwidth]{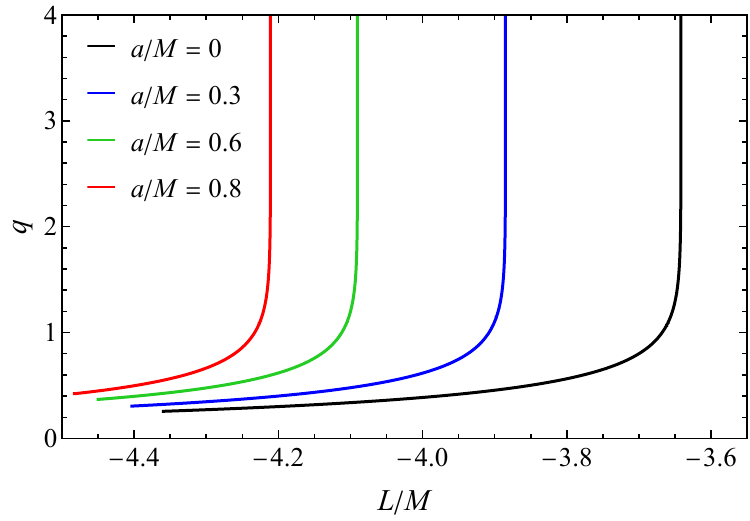}\label{qL-d}}
	\caption{The rational number $q$ as a function of $L/M$ with different $\alpha$ and $a/M$ for prograde and retrograde periodic orbits with $E=0.97$.}
	\label{qL}
\end{figure}

The dependence of $q$ on $L/M$ for prograde and retrograde orbits with $E=0.97$ is presented in Fig.~\ref{qL}. In all cases, $q$ reaches a finite minimum at the stable circular orbit and diverges as $L/M$ approaches its critical value associated with the unstable circular orbit. One can see from Figs.~\ref{qL-a} and~\ref{qL-b} that $q$ decreases with the increase of $L/M$ and diverges at the lower bound for prograde orbits. Moreover, this lower bound decreases as either $\alpha$ or $a/M$ increases. For the retrograde orbits shown in Figs.~\ref{qL-c} and~\ref{qL-d}, $q$ grows slowly at first and then diverges at the upper bound as $L/M$ increases. Unlike the prograde case, this upper bound shifts to larger values of $L/M$ with the increase of $\alpha$ and to smaller values with the increase of $a/M$.

\begin{figure}[htbp]
	\centering
	\includegraphics[width=0.32\textwidth]{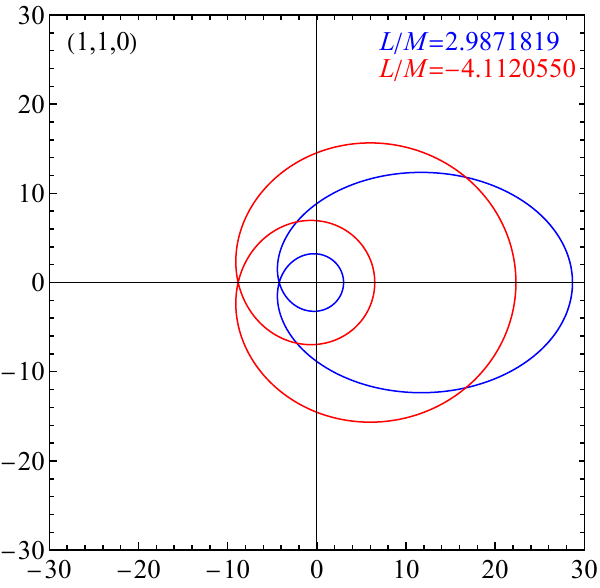}
	\includegraphics[width=0.32\textwidth]{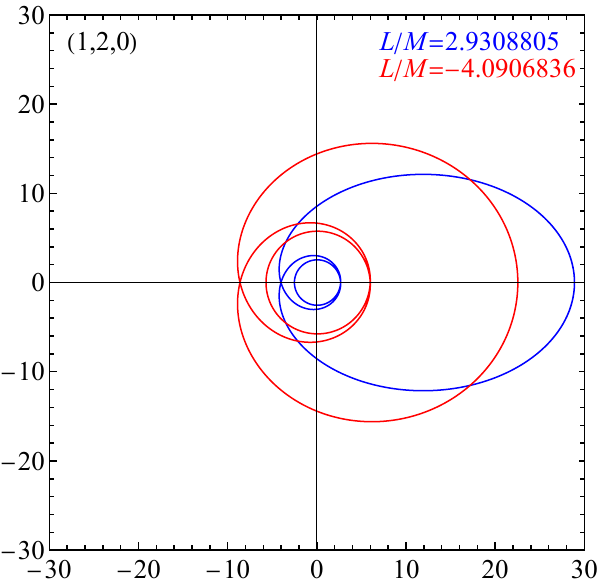}
	\includegraphics[width=0.32\textwidth]{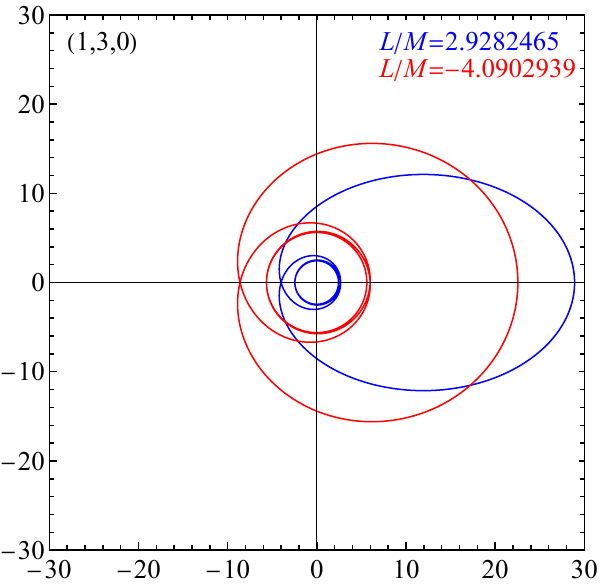}
	\includegraphics[width=0.32\textwidth]{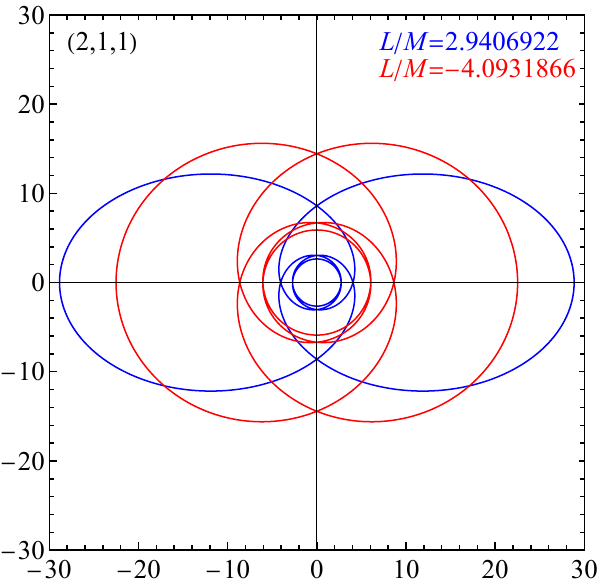}
	\includegraphics[width=0.32\textwidth]{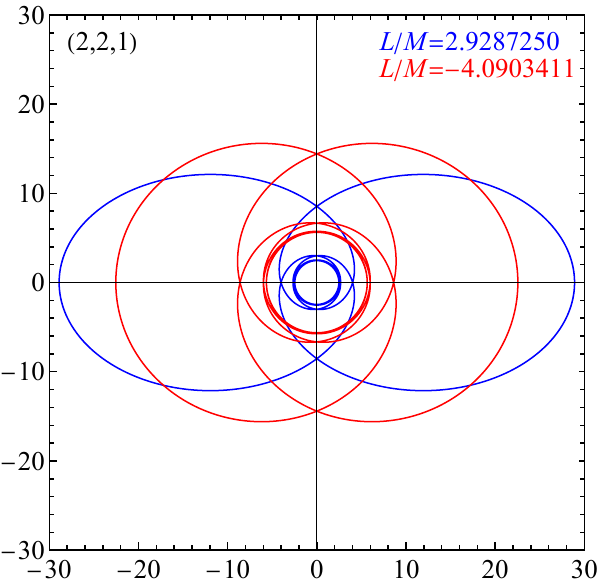}
	\includegraphics[width=0.32\textwidth]{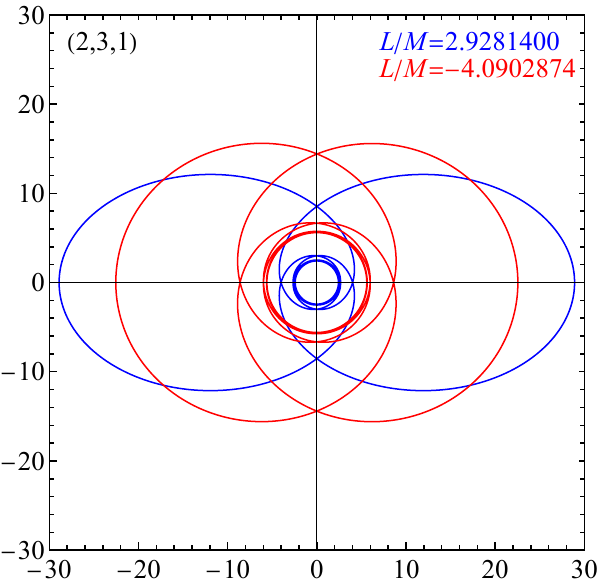}
	\includegraphics[width=0.32\textwidth]{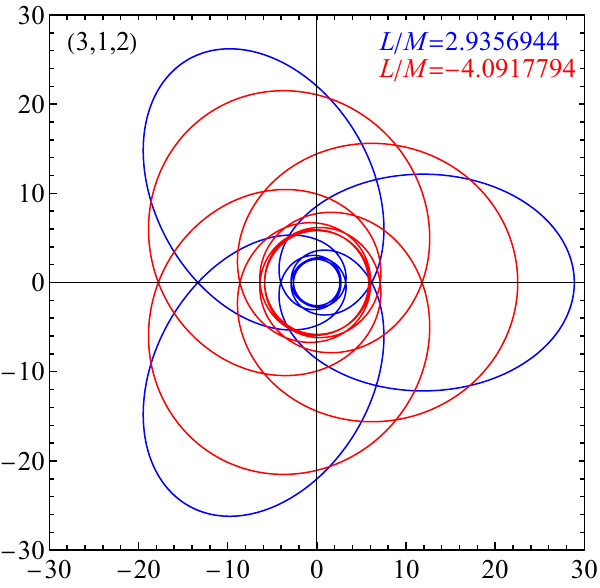}
	\includegraphics[width=0.32\textwidth]{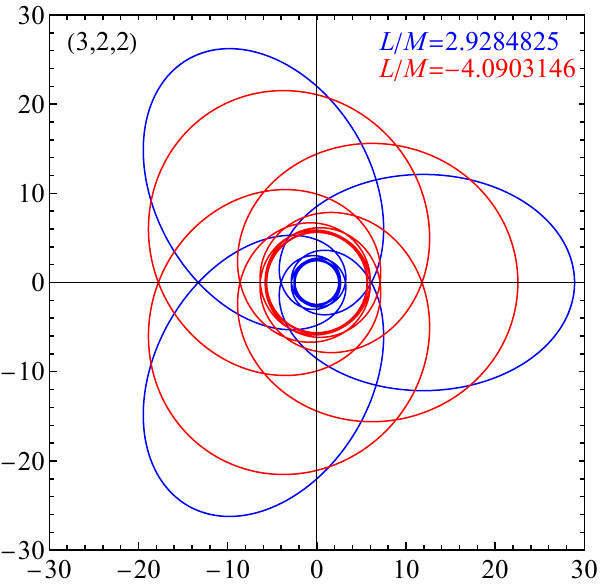}
	\includegraphics[width=0.32\textwidth]{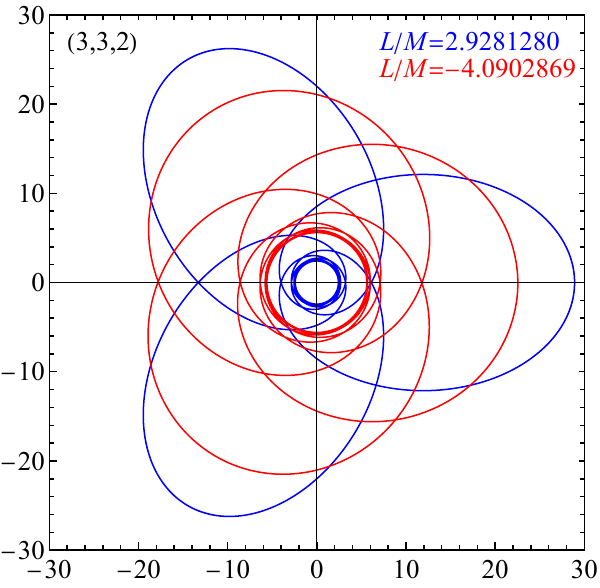}
	\includegraphics[width=0.32\textwidth]{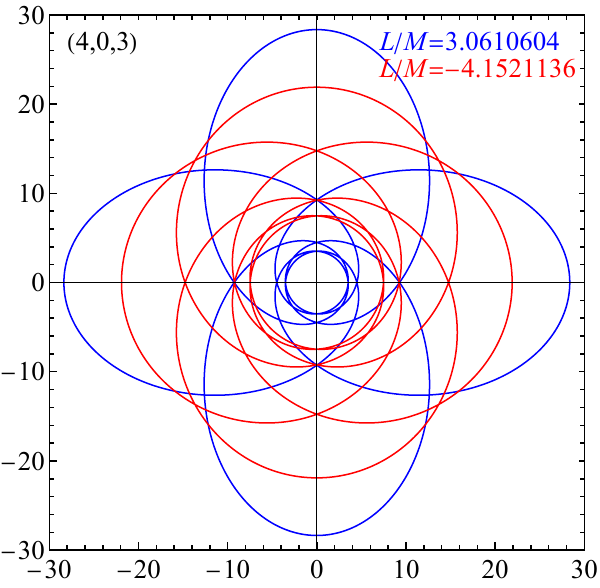}
	\includegraphics[width=0.32\textwidth]{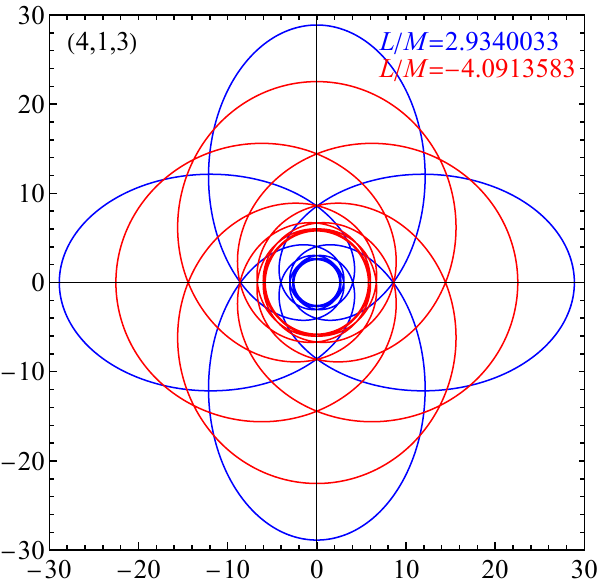}
	\includegraphics[width=0.32\textwidth]{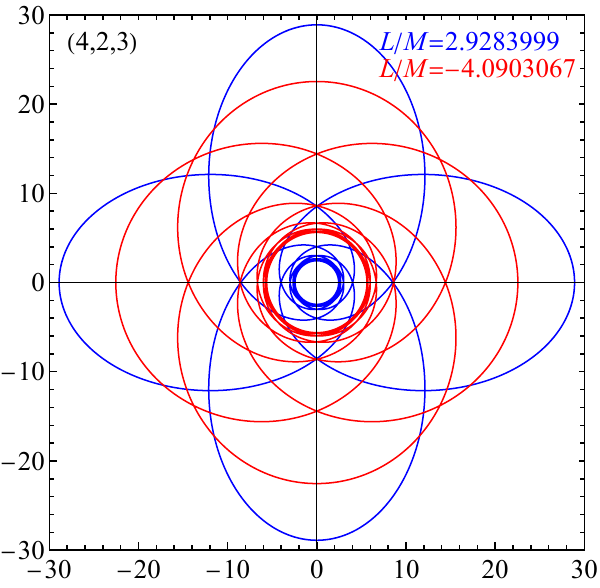}
	\caption{The periodic orbits for different $(z, w, v)$ with $\alpha=0.3$, $a/M=0.6$, and $E=0.97$. In each panel, the blue curve corresponds to the prograde orbit and the red curve to the retrograde orbit.}
	\label{Table}
\end{figure}

\begin{figure}[htbp]
	\centering
	\subfigure[$a/M=0.6$]{\includegraphics[width=0.45\textwidth]{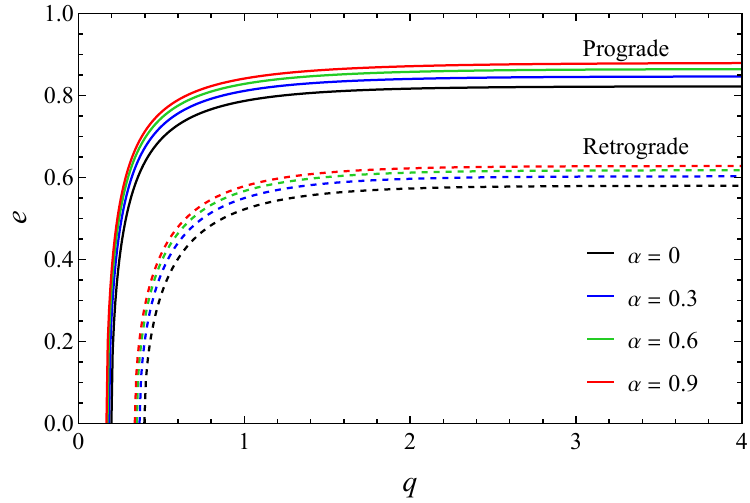}\label{qe-1}}
	\subfigure[$\alpha=0.3$]{\includegraphics[width=0.45\textwidth]{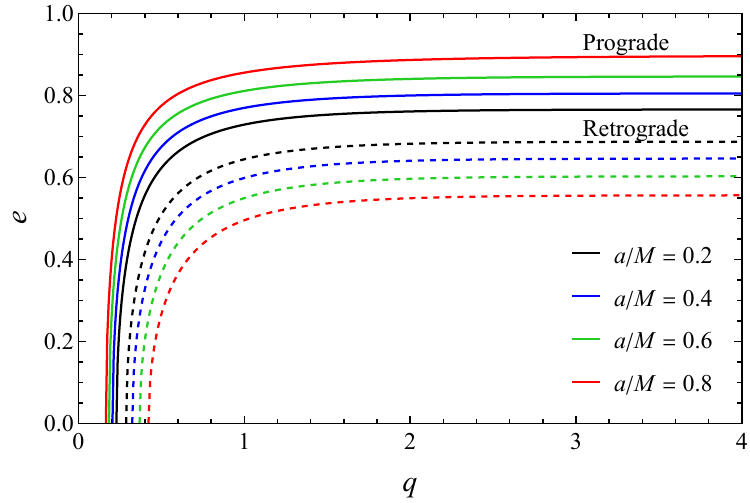}\label{qe-2}}
	\caption{The orbital eccentricity $e$ as a function of $q$ with different $\alpha$ and $a/M$ for $E=0.97$. In each panel, the upper solid curves correspond to prograde orbits and the lower dashed curves to retrograde orbits.}
	\label{qe}
\end{figure}

Prograde and retrograde periodic orbits with different $(z,w,v)$ in the Kerr--MOG spacetime are displayed in Fig.~\ref{Table}. Each panel gives the corresponding $(z,w,v)$ and $L/M$ for the prograde and retrograde orbits shown in the equatorial plane of $x=r\cos\phi$ and $y=r\sin\phi$. Orbits with larger $z$ have more leaves and form more intricate patterns, whereas larger $w$ adds whirls before the particle reaches the next apastron. For the same $(z,w,v)$, the prograde and retrograde orbits have the same numbers of leaves and whirls but the particles move in opposite directions. It is interesting to note that the retrograde orbits have larger $|L/M|$ than their prograde counterparts. In each panel of Fig.~\ref{Table}, the prograde orbit comes closer to the black hole at the periastron and reaches a larger radius at the apastron than the retrograde orbit. Accordingly, we use the two turning points to define the orbital eccentricity
\begin{equation}
e=\frac{r_a-r_p}{r_a+r_p},
\end{equation}
which describes the shape of the orbit. Fig.~\ref{qe} shows how the orbital eccentricity varies with $q$ for different $\alpha$ and $a$ with the fixed energy $E=0.97$. We find that the prograde orbits have larger eccentricities than the retrograde orbits for the fixed $q$, $\alpha$ or $a/M$, which agrees with the findings in Fig.~\ref{Table}. For both prograde and retrograde orbits, the eccentricity rises rapidly from $e=0$ at the stable circular orbit and increases more gradually at larger $q$. The slower increase in the eccentricity at larger $q$ is consistent with the behavior of orbits approaching a homoclinic orbit, in which the number of whirls near the periastron increases while the radial turning points approach their limiting values. Moreover, for a fixed $q$, a larger $\alpha$ leads to larger eccentricities for both prograde and retrograde orbits, whereas a larger $a/M$ makes prograde orbits have a larger eccentricity but retrograde orbits have a smaller eccentricity.

\begin{figure}[htbp]
	\centering
	\subfigure[Prograde]{
		\includegraphics[width=0.32\linewidth]{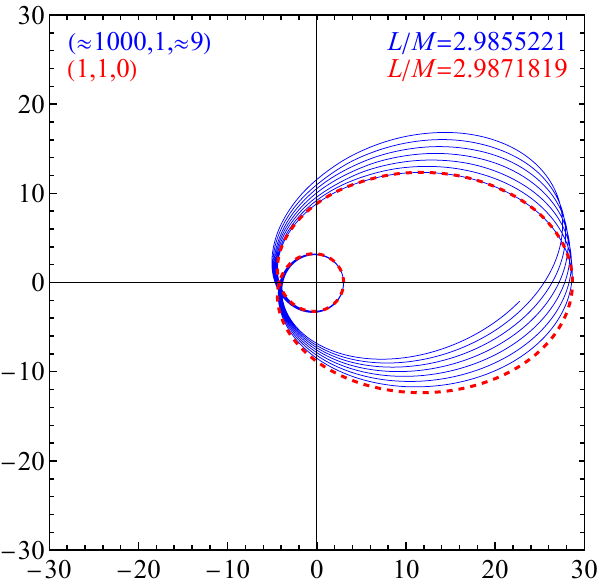}
		\includegraphics[width=0.32\linewidth]{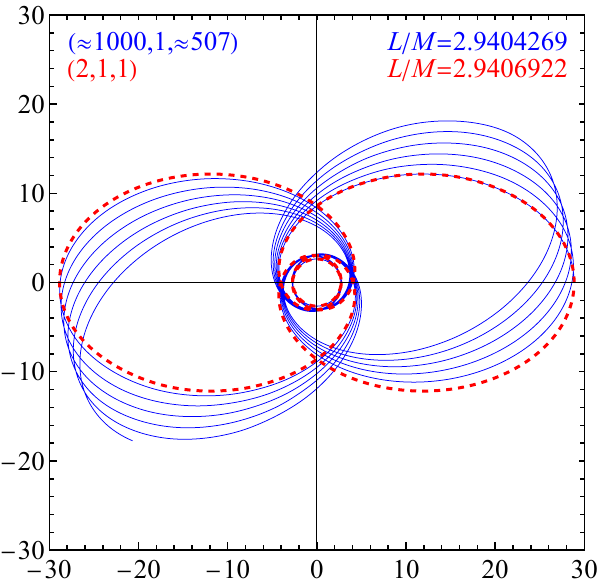}
		\includegraphics[width=0.32\linewidth]{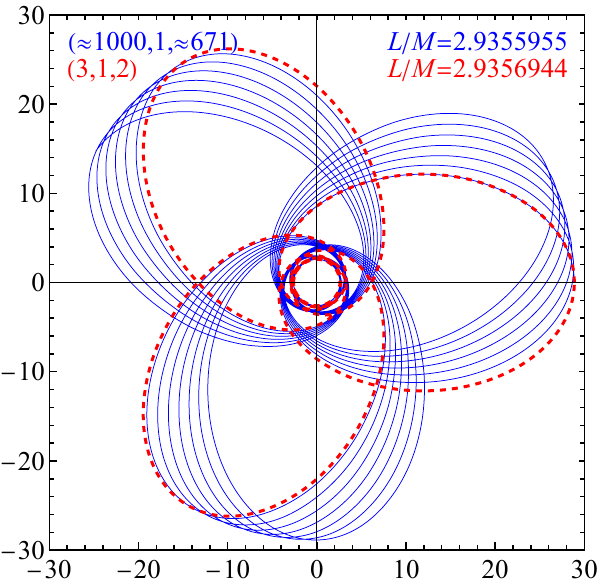}}
	\subfigure[Retrograde]{
		\includegraphics[width=0.32\linewidth]{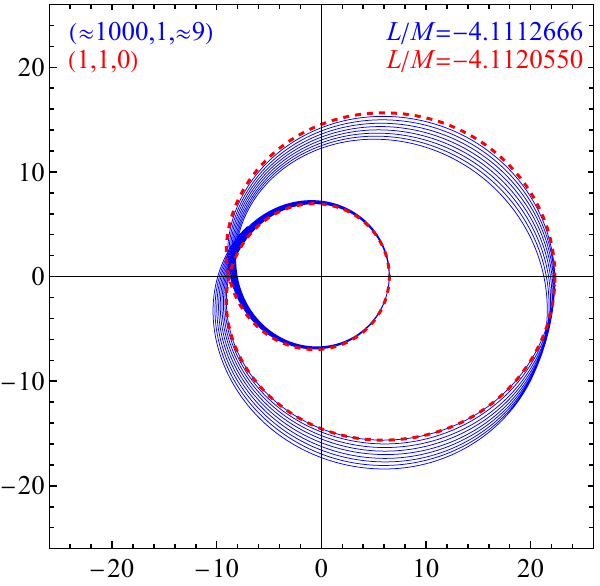}
		\includegraphics[width=0.32\linewidth]{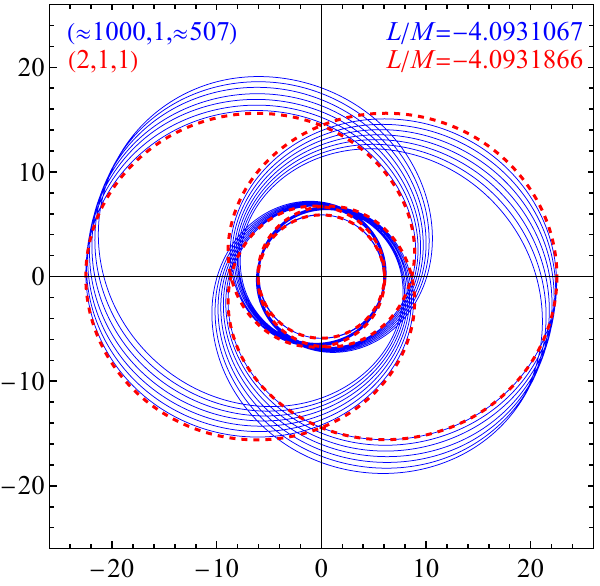}
		\includegraphics[width=0.32\linewidth]{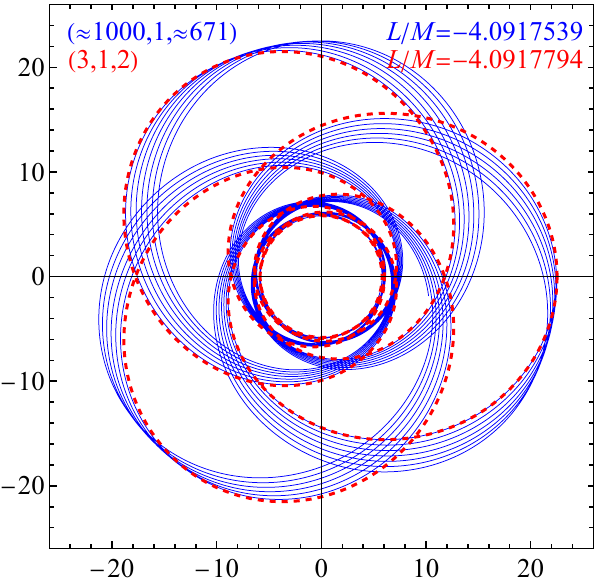}}
	\caption{The periodic orbits and nearby aperiodic orbits with approximate $(z,w,v)$ labels for $\alpha=0.3$, $a/M=0.6$ and $E=0.97$. In each panel, the red dashed curve represents a periodic orbit and the blue solid curve represents a nearby aperiodic orbit.}\label{xyc}
\end{figure}

Since an irrational value of $q$ can be approximated arbitrarily closely by a rational one, the motion along a generic bound orbit can be approximated by a nearby periodic orbit~\cite{Levin:2008mq}. Specifically, a closed orbit with $q=w+v/z$ provides such an approximation to a nearby aperiodic orbit with $q=w+v/z+\zeta$, where $\zeta$ is irrational and $0<\zeta\ll1$. From one apastron to the next apastron, the particle on the aperiodic orbit sweeps through an additional angle $2\pi\zeta$ in the direction of motion, thereby precessing without ever closing. We illustrate this behavior in Fig.~\ref{xyc} for particles moving around a Kerr--MOG black hole, the red dashed curves represent the closed periodic orbits with $q=1$, $1+1/2$, $1+2/3$ and the blue solid curves represent the nearby aperiodic orbits with $\zeta\approx9/1000$, $7/1000$, $13/3000$, from left to right. It is obvious that the nearby prograde aperiodic orbits in the upper row exhibit the counterclockwise precession, whereas the retrograde counterparts in the lower row exhibit the clockwise precession, which can be used as a powerful tool to probe prograde and retrograde orbits. Considering Fig. 15 in Ref.~\cite{Levin:2008mq} for the Kerr black hole ($\alpha=0$), we note that the MOG parameter $\alpha$ cannot modify this result. In both cases, the nearby aperiodic orbit exhibits a leaf pattern similar to that of its periodic counterpart, but the pattern slowly precesses and the orbit never closes. The precessing orbit can be approximated by the nearby periodic one over a few radial periods.

\section{Numerical Kludge waveforms}\label{sec:NKwaveforms}
Now we are in a position to study the gravitational radiation emitted by a stellar-mass object moving along the periodic orbits obtained above around the supermassive Kerr--MOG black hole. These waves carry information about the periodic orbit and the MOG parameter $\alpha$ that future detectors may be able to probe. Because the orbital parameters of an EMRI evolve on a timescale much longer than the orbital period, we adopt the adiabatic approximation \cite{Hughes:2005qb,Drasco:2006}. Over a few orbital periods, we treat the energy and angular momentum of the small object as approximately constant and assume the motion to be geodesic. We compute the waveform with the numerical kludge method \cite{Babak:2006uv} by numerically integrating the timelike geodesic equations in the Kerr--MOG spacetime to obtain the periodic trajectory and then using the quadrupole formula.

Following the numerical kludge method of Ref.~\cite{Babak:2006uv}, we identify the Boyer--Lindquist coordinates with spherical polar coordinates in flat space and project the trajectory of the small object onto the Cartesian coordinates $(x,y,z)$, as shown below
\begin{align}
	x=r\sin\theta\cos\phi,\qquad y=r\sin\theta\sin\phi,\qquad z=r\cos\theta .
\end{align}
In terms of the mass quadrupole moment, the metric perturbation $h_{ij}$ is given by
\begin{align}\label{hij}
	h_{ij}=\frac{2}{D_L}\frac{d^2 I_{ij}}{dt^2},
\end{align}
where $D_L$ is the luminosity distance to the source. For an object of mass $m$ on the trajectory $Z^i(t)$, the mass quadrupole moment is defined as
\begin{align}\label{Iij}
	I^{ij}=m\int d^3x\,x^i x^j\,\delta^{(3)}\!\left(x^i-Z^i(t)\right).
\end{align}
Combining Eqs.~\eqref{hij} and~\eqref{Iij}, one can obtain the metric perturbation as
\begin{align}
	h_{ij}=\frac{2m}{D_L}\left(a_i x_j+a_j x_i+2v_i v_j\right),
\end{align}
where $v_i$ and $a_i$ are the velocity and acceleration components of the small object. The plus and cross polarizations are obtained by projecting $h_{ij}$ onto the plane orthogonal to the observer's line of sight,
\begin{align}\label{polarizations}
	h_+=\frac{1}{2}\left(h_{\Theta\Theta}-h_{\Phi\Phi}\right),\qquad
	h_\times=h_{\Phi\Theta},
\end{align}
where the components are
\begin{align}\label{component}
	\begin{aligned}
		h_{\Theta\Theta}
		&= \cos^2\Theta
		\left(h_{xx}\cos^2\Phi+h_{xy}\sin 2\Phi+h_{yy}\sin^2\Phi\right)
		+h_{zz}\sin^2\Theta\\
		&\quad-\sin 2\Theta
		\left(h_{xz}\cos\Phi+h_{yz}\sin\Phi\right),\\
		h_{\Phi\Theta}
		&= \cos\Theta
		\left(-\tfrac{1}{2}h_{xx}\sin 2\Phi+h_{xy}\cos 2\Phi
		+\tfrac{1}{2}h_{yy}\sin 2\Phi\right)\\
		&\quad+\sin\Theta
		\left(h_{xz}\sin\Phi-h_{yz}\cos\Phi\right),\\
		h_{\Phi\Phi}
		&= h_{xx}\sin^2\Phi-h_{xy}\sin 2\Phi+h_{yy}\cos^2\Phi.
	\end{aligned}
\end{align}
The waveforms are computed for an EMRI system with prograde and retrograde periodic orbits in which a small object of mass $m=10M_\odot$ moves around a supermassive Kerr--MOG black hole of mass $M=10^6M_\odot$, where $M_\odot$ is the solar mass. We take the luminosity distance to be $D_L=200\,\mathrm{Mpc}$ and set both the latitudinal angle $\Theta$ and the azimuthal angle $\Phi$ of the observer to $\pi/4$. 

\begin{figure}[htbp]
	\centering
	\subfigure[$a/M=0.3$]{
		\begin{minipage}{0.98\linewidth}
			\centering
			\includegraphics[width=0.85\linewidth]{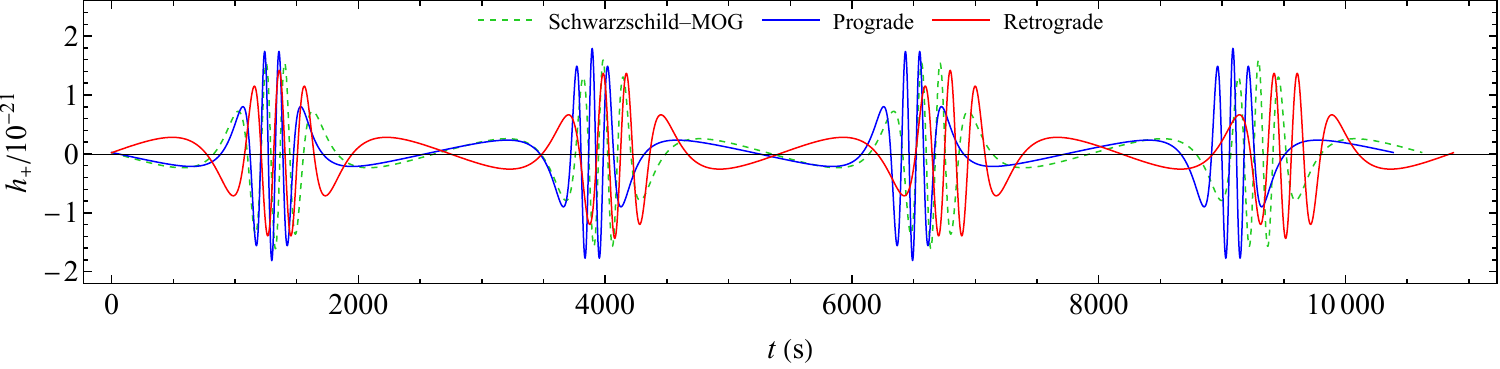}
			\includegraphics[width=0.85\linewidth]{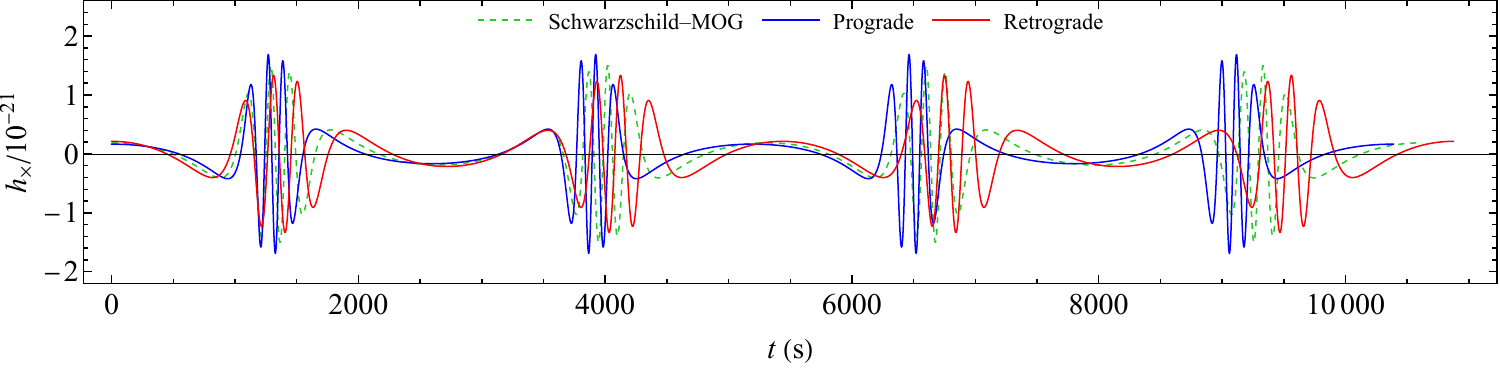}
	\end{minipage}}
	\subfigure[$a/M=0.6$]{
		\begin{minipage}{0.98\linewidth}
			\centering
			\includegraphics[width=0.85\linewidth]{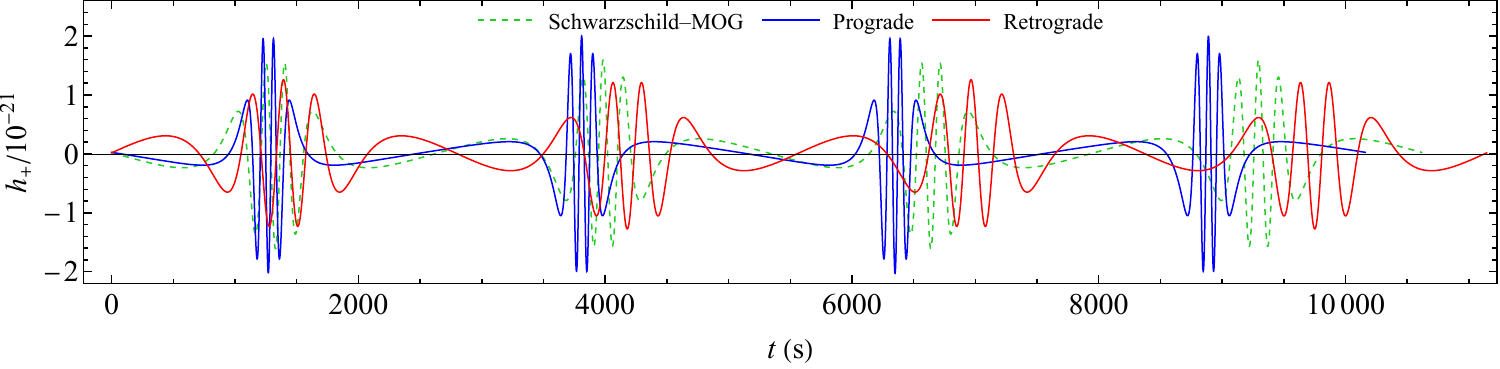}
			\includegraphics[width=0.85\linewidth]{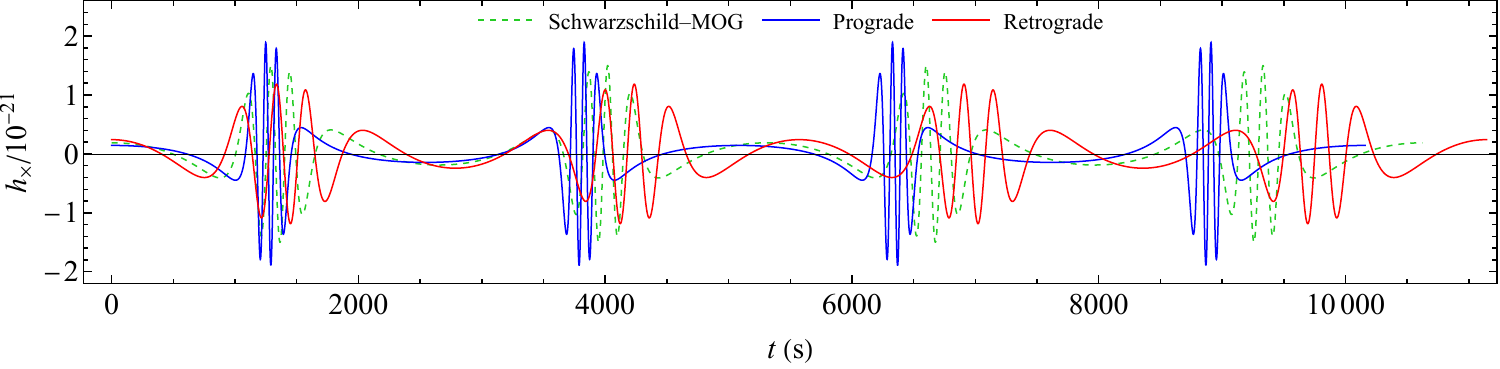}
	\end{minipage}}
	\caption{The gravitational waveforms from a test object of $m = 10M_{\odot}$ moving along periodic orbits with $(z, w, v) = (4, 1, 1)$ and $E = 0.97$ around a supermassive Kerr--MOG black hole with $M = 10^{6}M_{\odot}$ and $\alpha=0.3$. In each panel, the green dashed lines show the nonrotating Schwarzschild--MOG case, while the blue and red solid lines represent prograde and retrograde waveforms.}
	\label{wave1}
\end{figure}

In Fig.~\ref{wave1}, we plot the gravitational waveforms generated by prograde and retrograde periodic orbits with $(z,w,v)=(4,1,1)$. As a matter of fact, the other choices will not qualitatively modify our results. Both the $h_+$ and $h_\times$ waveforms present the characteristic zoom-whirl structure, reflecting the distinct zoom and whirl phases of the corresponding orbital motion, which is shown in Fig.~\ref{eg411}. Compared with the nonrotating Schwarzschild--MOG case, the prograde waveforms have larger peak amplitudes and exhibit a phase advance because the black hole spin shortens the orbital period of prograde orbits but lengthens that of retrograde orbits, whereas the retrograde waveforms have smaller peak amplitudes and exhibit a phase lag. Moreover, the differences in the peak amplitude and phase between the prograde and retrograde waveforms become more apparent as $a/M$ increases. These results demonstrate that the black hole spin has a significant influence on the amplitude and phase of gravitational radiation with opposite effects for prograde and retrograde orbital motion.

\begin{figure}[htbp]
	\centering
	\subfigure[Prograde]{
		\begin{minipage}{0.98\linewidth}
			\centering
			\includegraphics[width=0.85\linewidth]{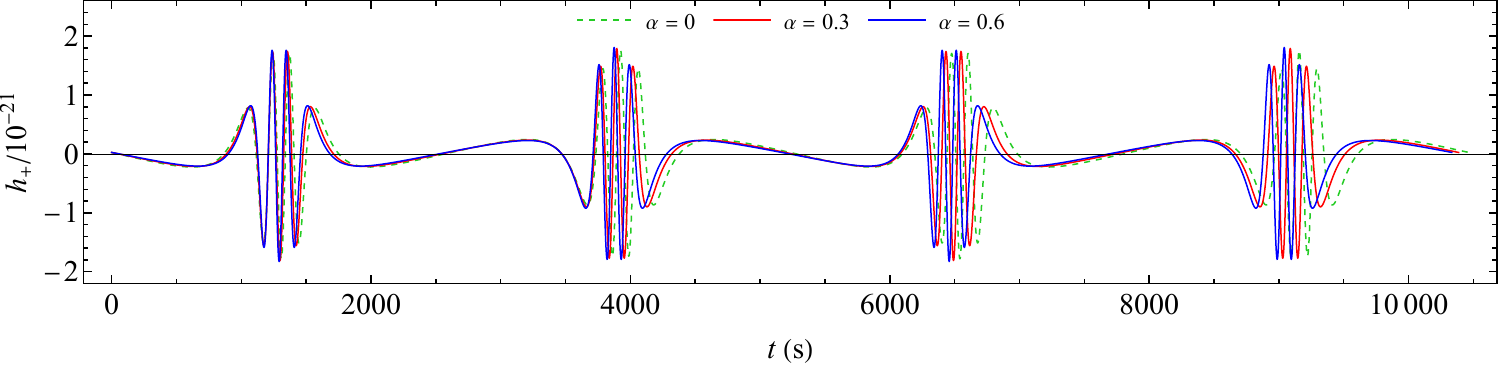}
			\includegraphics[width=0.85\linewidth]{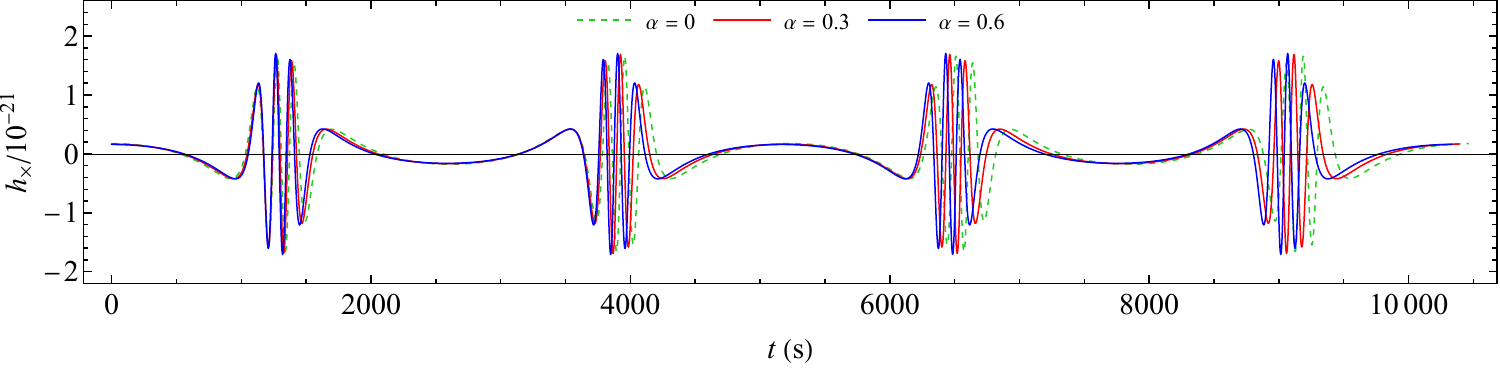}
	\end{minipage}}
	\subfigure[Retrograde]{
		\begin{minipage}{0.98\linewidth}
			\centering
			\includegraphics[width=0.85\linewidth]{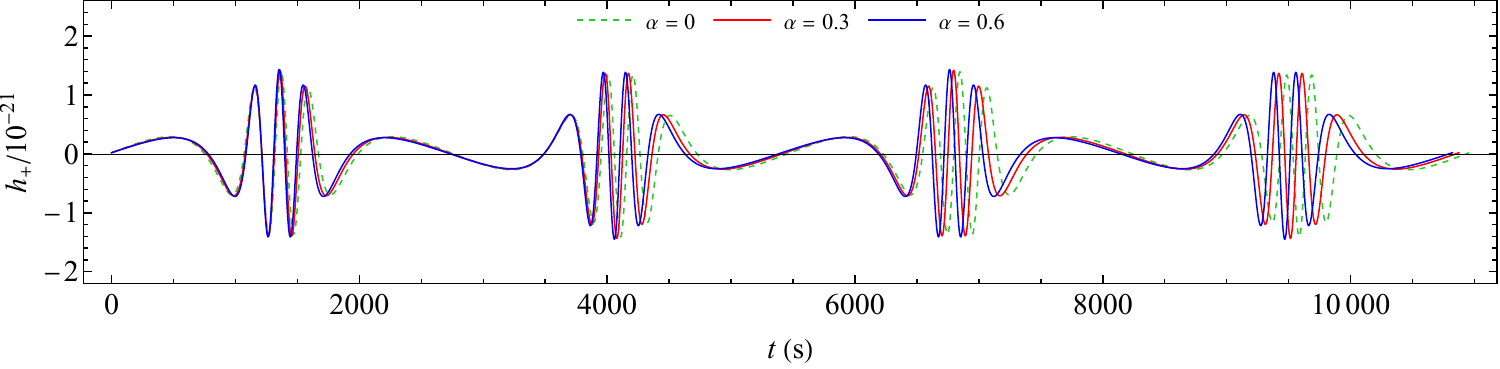}
			\includegraphics[width=0.85\linewidth]{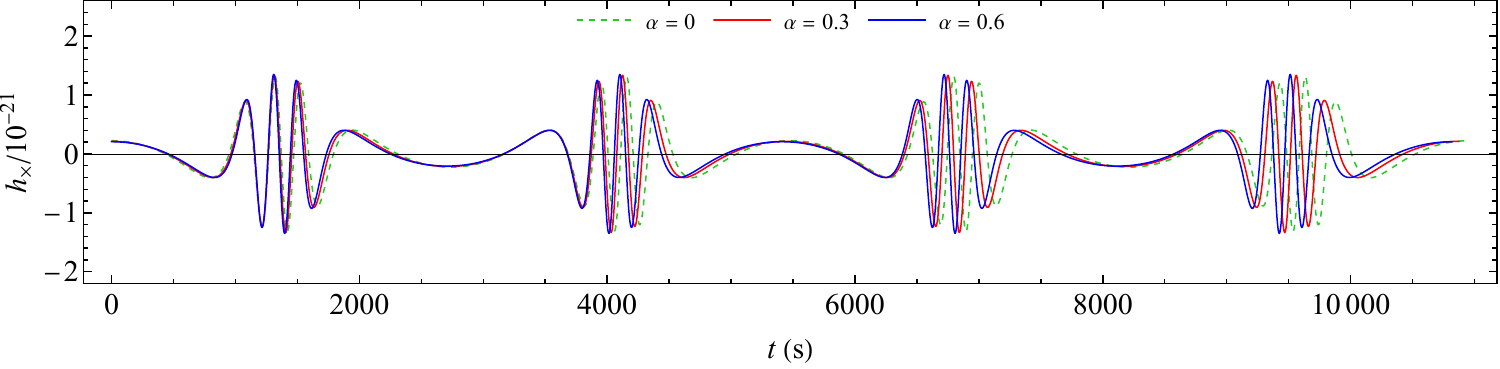}
	\end{minipage}}
	\caption{The gravitational waveforms from a test object of mass $m=10M_{\odot}$ moving along prograde and retrograde periodic orbits with $(z,w,v)=(4,1,1)$ and $E = 0.97$ around a supermassive Kerr--MOG black hole with $M=10^{6}M_{\odot}$ and $a/M=0.3$ for different values of the MOG parameter $\alpha$.}
	\label{wave411}
\end{figure}

Fig.~\ref{wave411} turns to the role of the MOG parameter $\alpha$, which shows how the $(4,1,1)$ prograde and retrograde waveforms change with $\alpha$. We observe that the phases of both prograde and retrograde waveforms advance as the MOG parameter $\alpha$ increases, but their amplitudes change little, which agrees well with the findings shown in Ref. \cite{Qiao:2024gfb}. For the waveforms of both prograde and retrograde orbits, the phase difference relative to the Kerr case ($\alpha=0$) accumulates over successive cycles and is therefore more apparent over time. This accumulated phase difference may help constrain the MOG parameter in future GW observations.

\begin{figure}[htbp]
	\centering
	\subfigure[Prograde]{
			\includegraphics[width=0.45\linewidth]{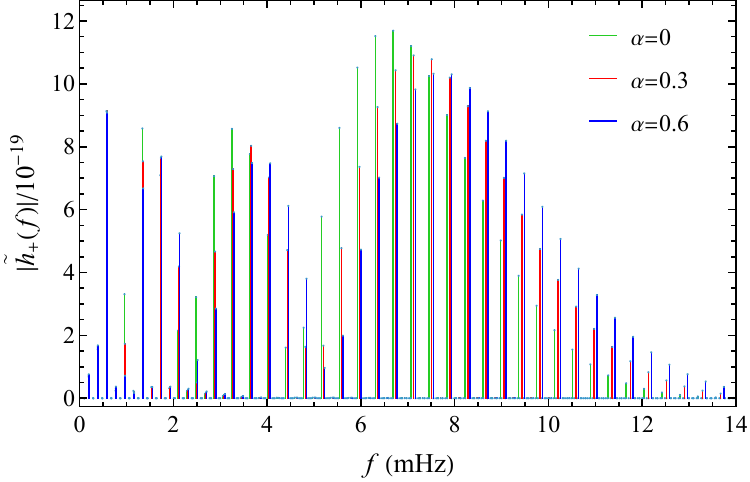}
			\includegraphics[width=0.45\linewidth]{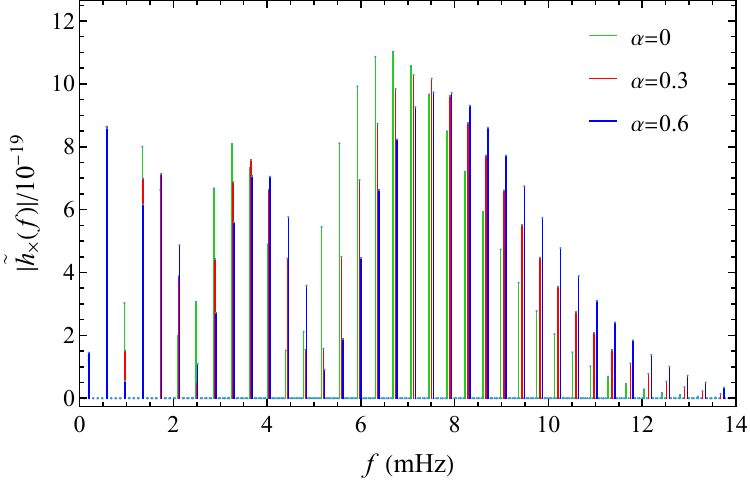}}
	\subfigure[Retrograde]{
			\includegraphics[width=0.45\linewidth]{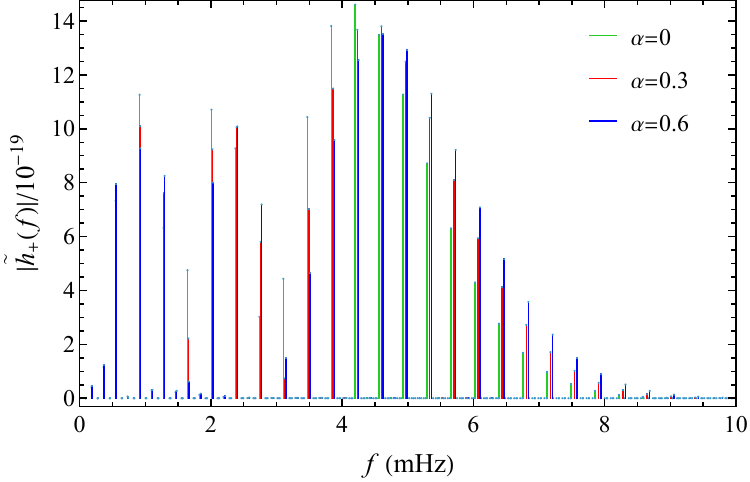}
			\includegraphics[width=0.45\linewidth]{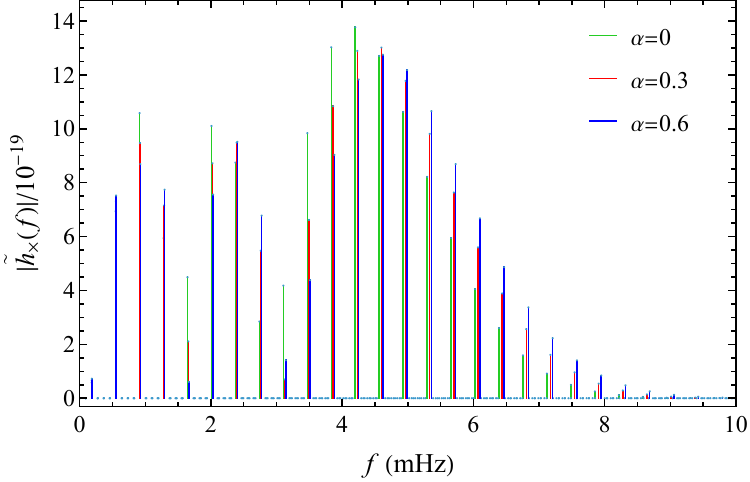}}
	\caption{The absolute frequency spectra $|\tilde{h}_{+}(f)|$ and $|\tilde{h}_{\times}(f)|$ corresponding to the waveforms in Fig.~\ref{wave411}.}
	\label{hFourier1}
\end{figure}

On the other hand, the waveforms from prograde and retrograde periodic orbits are worth examining in the frequency domain to characterize the frequency distribution of the signals. We perform discrete Fourier transforms on the time-domain gravitational waveforms, plotting the resulting absolute frequency spectra $|\tilde h_{+}(f)|$ and $|\tilde h_{\times}(f)|$ in Fig.~\ref{hFourier1} for the prograde and retrograde periodic orbits of $(z,w,v)=(4,1,1)$ with different values of $\alpha$. We note that the dominant spectral lines lie primarily in the millihertz range, which falls within the sensitivity ranges of space-based GW detectors. 

\begin{figure}[htbp]
	\centering
	\subfigure[Prograde]{\includegraphics[width=0.45\textwidth]{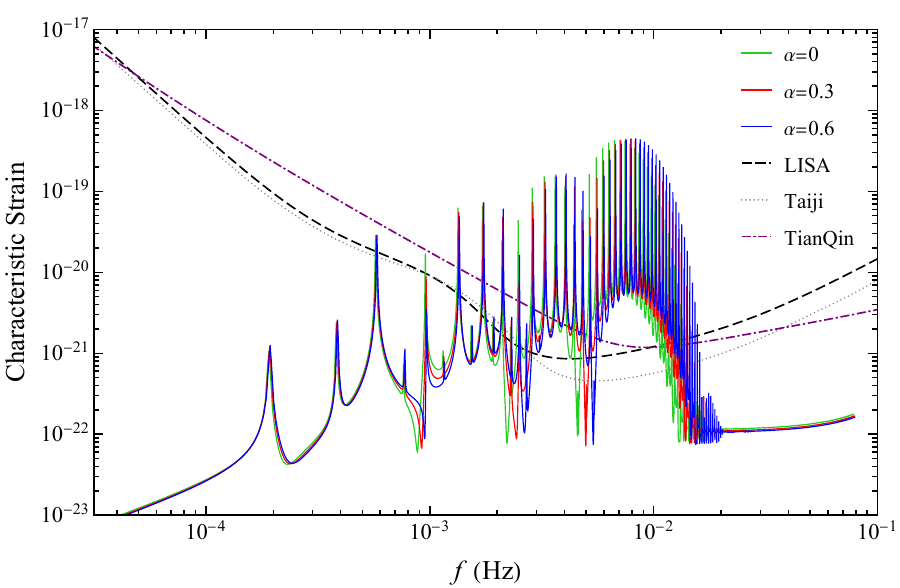}} 
	\subfigure[Retrograde]{\includegraphics[width=0.45\textwidth]{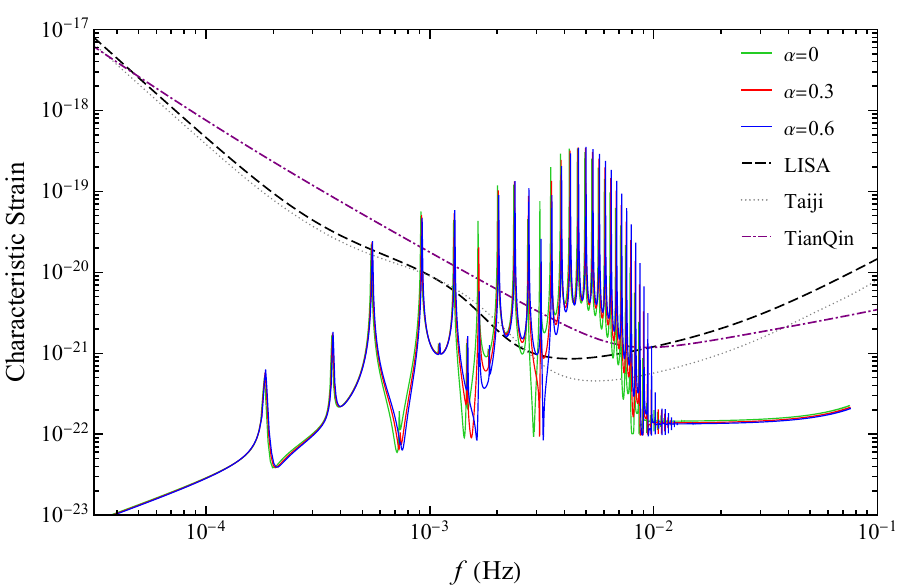}}
	\caption{The characteristic strains $h_{\mathrm{c}}(f)$ corresponding to the waveforms in Fig.~\ref{wave411}, compared with the sensitivity curves of LISA, Taiji and TianQin.}
	\label{hFourier2}
\end{figure}

To compare the GW signals with the detector sensitivity curves, we further use the frequency-domain spectra $\tilde{h}_{+}(f)$ and $\tilde{h}_{\times}(f)$ of the gravitational waveforms shown in Fig.~\ref{wave411}. In terms of these two spectra, the characteristic strain is defined by
\begin{equation}\label{hc}
	h_{\mathrm{c}}(f)=2f\left[|\tilde h_{+}(f)|^{2}+|\tilde h_{\times}(f)|^{2}\right]^{1/2}.
\end{equation}
We show the resulting characteristic strain curves together with the sensitivity curves of LISA \cite{Robson:2018ifk}, Taiji \cite{TaijiReference,Liu2023Taiji} and TianQin \cite{TianQinReference,Mei2021TianQin} in Fig.~\ref{hFourier2}. Obviously, parts of the characteristic strains for both prograde and retrograde orbits with the MOG parameters $\alpha=0$, $0.3$ and $0.6$
exceed all three sensitivity curves of LISA, Taiji and TianQin, which suggests that the GWs emitted by a compact object from both types of periodic orbits and the MOG corrections may be detectable by these detectors \cite{Gong:2021gvw}. 
 

\section{Conclusion}\label{sec:conclusion}
In this work, we have investigated the prograde and retrograde periodic orbits around a Kerr--MOG black hole and presented the corresponding gravitational waveforms. We obtained the timelike geodesic equations together with the conditions for the MBO and ISCO, and showed the allowed regions for prograde and retrograde bound motions in the plane of the conserved energy and the azimuthal angular momentum per unit rest mass. It was found that a larger deviation from the Kerr case arises in the allowed regions for the bound motion as the MOG parameter $\alpha$ increases. Subsequently, we compared the prograde and retrograde periodic orbits with the same energy and noted that although these two cases of periodic orbits have the same numbers of leaves and whirls, the prograde orbits have smaller absolute values of the angular momentum than their retrograde counterparts. We observed that, for both prograde and retrograde orbits, the eccentricity rises rapidly from $e=0$ at the stable circular orbit and increases more gradually at larger values of the rational number $q$, where $q$ is used to classify periodic orbits. For a fixed $q$, with the increase of $\alpha$, the eccentricity increases for both cases of periodic orbits. In contrast, an increase in the black hole spin leads to a larger eccentricity for prograde orbits but a smaller one for retrograde orbits. It is worth noting that such a difference in the effects of the MOG parameter and the black hole spin on the orbital eccentricity can hardly be revealed by considering the prograde orbits alone. Thus, periodic orbits provide a useful way to understand the complicated motion of particles along generic bound orbits. On the other hand, the aperiodic orbits exhibit the same leaf patterns as their periodic counterparts, but these patterns precess with time. Obviously, the nearby prograde aperiodic orbits exhibit counterclockwise precession, whereas their retrograde counterparts exhibit clockwise precession, which can be used as an effective tool to probe prograde and retrograde orbits.

Furthermore, we employed the numerical kludge method to calculate the gravitational waveforms generated by a stellar-mass object moving along the prograde and retrograde periodic orbits around a supermassive Kerr--MOG black hole in the adiabatic approximation. We observed that both the $h_+$ and $h_\times$ waveforms exhibit the zoom-whirl structure of the corresponding periodic orbits. Compared with the nonrotating Schwarzschild--MOG case, the waveform from prograde periodic orbits has a larger peak amplitude and exhibits a phase advance, whereas that from retrograde periodic orbits has a smaller peak amplitude and exhibits a phase lag. The differences in the peak amplitude and phase between the prograde and retrograde waveforms increase with the black hole spin. In contrast, we found that both prograde and retrograde waveforms exhibit a phase advance as the MOG parameter $\alpha$ increases, while their amplitudes change little. The phase difference relative to the Kerr case ($\alpha=0$) accumulates over successive cycles and becomes more apparent with time. This accumulated phase difference may help constrain the MOG parameter $\alpha$ in future GW observations. Finally, in order to explore the potential detectability of the GWs emitted from these periodic orbits, we performed discrete Fourier transforms on the time-domain waveforms and obtained the corresponding frequency spectra. It was shown that the dominant spectral lines for both prograde and retrograde periodic orbits lie in the millihertz range, which falls within the sensitivity ranges of LISA, Taiji and TianQin. We noted that parts of the characteristic strain curves for both prograde and retrograde periodic orbits exceed the sensitivity curves of all three detectors, suggesting that these GW signals may be detectable by future space-based GW detectors.

\begin{acknowledgments}
	
This work was supported by the National Natural Science Foundation of China (Grant Nos. 12675067, 12275079 and 12035005), the National Key Research and Development Program of China (Grant No. 2020YFC2201400), the Hunan Provincial Innovation Foundation for Postgraduate (Grant No. CX20260660) and the Innovative Research Group of Hunan Province (Grant No. 2024JJ1006).
	
\end{acknowledgments}

\bibliography{Ref}

\end{document}